\documentclass[journal]{IEEEtran}

\usepackage[T1]{fontenc}
\usepackage[latin9]{inputenc}
\usepackage{float}
\usepackage{amsmath}
\usepackage{amsthm}
\usepackage{amssymb}
\usepackage{graphicx}
\usepackage{stfloats}
\usepackage{cite} 
\usepackage{xcolor}
\usepackage{bbm}
\usepackage{multirow}
\usepackage{multicol}
\usepackage{caption}
\usepackage{subfig}
\usepackage{makecell}

\usepackage{cuted}

\makeatletter

\floatstyle{ruled}
\newfloat{algorithm}{tbp}{loa}
\providecommand{\algorithmname}{Algorithm}
\floatname{algorithm}{\protect\algorithmname}

\theoremstyle{plain}

\theoremstyle{plain}

\IEEEoverridecommandlockouts
\usepackage{cite}
\usepackage{amsfonts}\usepackage{algorithmic}
\usepackage{textcomp}
\usepackage{etoolbox}

\def\BibTeX{{\rm B\kern-.05em{\sc i\kern-.025em b}\kern-.08em
    T\kern-.1667em\lower.7ex\hbox{E}\kern-.125emX}}

\patchcmd{\@maketitle}
  {\addvspace{0.5\baselineskip}\egroup}
  {\addvspace{-1\baselineskip}\egroup}
  {}
  {}

\makeatother

\providecommand{\propositionname}{Proposition}
\providecommand{\theoremname}{Theorem}

\begin{document}

\title{\huge Image-Splitting Multiple Access: Hybrid Semantic-Bit Image Transmission in Cell-Free MIMO Networks}

\author{Dogon Kim, \textit{Graduate Student Member}, \textit{IEEE} and Seok-Hwan Park, \textit{Senior Member}, \textit{IEEE} \thanks{
This work was supported in part by the National Research Foundation (NRF) of Korea, funded by the Ministry of Science and ICT (MSIT) under Grant RS-2026-25468472; and 
was supported in part by the ANCHOR program through the Jeonbuk ANCHOR Center, funded by the Ministry of Education (MOE) and the Jeonbuk State, Republic of Korea (2026-ANCHOR-13-JBU).
\textit{(Corresponding author: Seok-Hwan Park)}

The authors are with the School of Electrical Engineering, Hanyang University, Ansan, Republic of Korea (email: kdg8728@hanyang.ac.kr, seokhwanpark@hanyang.ac.kr).
}
}
\maketitle
\begin{abstract}
This letter proposes an image-splitting multiple access (ISMA) framework for hybrid semantic-bit image transmission in cell-free multiple-input multiple-output (MIMO) networks. Inspired by the rate-splitting multiple access principle, each user adaptively splits its image into semantic-oriented and bit-oriented components, which are independently encoded and simultaneously transmitted via superposition coding to enable a flexible tradeoff between transmission latency and image reconstruction quality.
Specifically, the received uplink signals are quantized and compressed at access points (APs) and forwarded to a central processor (CP) for joint decoding. We formulate a joint optimization problem for the splitting ratios, power control, fronthaul compression, and linear combining, to minimize a weighted sum of total delivery time and peak mean squared error (PMSE) of reconstructed images, and develop an efficient alternating optimization (AO) algorithm. Numerical results demonstrate that the proposed ISMA framework significantly outperforms benchmark schemes such as bit-only and semantic-only transmission methods, highlighting the potential of ISMA transmission for future cell-free MIMO networks.
\end{abstract}

\begin{IEEEkeywords}
Semantic communication, image splitting, superposition coding, hybrid semantic-bit transmission, cell-free MIMO, optimization.
\end{IEEEkeywords}

\theoremstyle{theorem}
\newtheorem{theorem}{Theorem} 
\theoremstyle{proposition}
\newtheorem{proposition}{Proposition} 
\theoremstyle{lemma}
\newtheorem{lemma}{Lemma} 
\theoremstyle{corollary}
\newtheorem{corollary}{Corollary} 
\theoremstyle{definition}
\newtheorem{definition}{Definition}
\theoremstyle{remark}
\newtheorem{remark}{Remark}

\section{Introduction}


Semantic communication (SemCom) has recently emerged as a promising paradigm for future sixth-generation (6G) wireless systems by transmitting task-relevant semantic information rather than accurately delivering all source bits \cite{Luo:WC22, Chaccour:CST25}.
In particular, deep joint source-channel coding-based SemCom has demonstrated strong potential for image transmission under limited communication resources, achieving robust reconstruction performance without relying on conventional separate source and channel coding \cite{Farsad:ICASSP18}.
Despite these advantages, SemCom does not universally outperform conventional bit communication (BitCom).
The relative effectiveness of SemCom and BitCom strongly depend on channel conditions, resource availability, and service requirements. 
In scenarios requiring exact information recovery or operating under favorable channel conditions, BitCom can still be more desirable. 
In contrast, SemCom becomes advantageous under stringent communication-resource constraints by prioritizing semantically important information. 
This observation has motivated recent studies on semantic-bit integrated communication architectures that aim to combine the advantages of both paradigms in a flexible manner.

Reference \cite{Zhang:JSAC25} investigated a semantic-bit coexisting communication system for image transmission and proposed a beamforming design that maximizes the semantic rate for SemCom user equipments (UEs) while satisfying the quality-of-service (QoS) requirements of BitCom UEs.
However, the considered framework is limited to a single-cell system with a single base station and mainly focuses on beamforming optimization under heterogeneous interference conditions. 
Reference \cite{Li:TWC25} studied adaptive semantic and bit communication for image transmission in a multi-access point (AP) multi-user network, where each UE selects either the SemCom mode or the BitCom mode. 
Although joint optimization of mode selection and resource allocation was considered, the proposed framework relies on exclusive mode selection for each UE and did not consider multi-AP cooperation for interference management.
Therefore, hybrid semantic-bit image transmission with fractional image splitting for cell-free MIMO networks remain largely unexplored.

In this work, inspired by the rate-splitting multiple access (RSMA) principle \cite{Mao:CST22}, we propose an image-splitting multiple access (ISMA) framework, in which each UE adaptively splits its image into semantic-oriented and bit-oriented components. These components are independently encoded and simultaneously transmitted via superposition coding, thereby enabling a flexible tradeoff between transmission latency and image reconstruction quality. Specifically, each AP forwards a quantized and compressed version of its received uplink signal to a central processor (CP) over a finite-capacity fronthaul link, where the BitCom and SemCom signals are jointly decoded.
Based on this framework, we formulate a joint optimization problem for the splitting ratios, power control, fronthaul compression, and linear combining variables to minimize a weighted sum of total delivery time and image reconstruction distortion measured by peak mean squared error (PMSE) \cite{Li:TWC25}.
To address the resulting nonconvex problem, we develop an alternating optimization (AO) algorithm. Numerical results demonstrate that the proposed ISMA framework achieves significant performance gains over conventional benchmark schemes with predetermined splitting ratios, including bit-only and semantic-only methods.

\section{System Model} \label{sec:System-Model}

We consider an image transmission system over the uplink of a cell-free MIMO system, where $K$ single-antenna UEs transmit individual images to a CP through $M$ APs each equipped with $n_A$ antennas and connected to the CP through a fronthaul link of capacity $C_F$ bits per sec (bps).
The image generated by UE $k$ is represented by the vector $\mathbf{u}_k\in\mathbb{R}^{n_U}$, where $n_U$ denotes the number of pixels in the image. Each element of $\mathbf{u}_k$ corresponds to a pixel intensity value ranging from 0 to $u_{\max} = 255$ \cite{Li:TWC25}.
We define the index sets $\mathcal{M}=\{1,2,\ldots,M\}$ and $\mathcal{K}=\{1,2,\ldots,K\}$.

The size of each image is $D_B$ bytes. When the image is transmitted in the semantic communication mode, the number of required transmitted symbols is given by $D_S = \delta D_B$, where $\delta$ represents the \textit{semantic extraction rate}, quantifying the average number of symbols needed to convey one byte of the original image data \cite{Li:TWC25, Bourtsoulatze:TCCN19}.

On the uplink wireless channel, each UE $k$ transmits a complex-valued signal $x_k$ satisfying $\mathbb{E}[|x_k|^2] = p_k\in[0,P_{\text{tx}}]$, where $P_{\text{tx}}$ denotes the maximum transmit power.
The received signal vector $\mathbf{y}_i\in\mathbb{C}^{n_A}$ at AP $i$ is expressed as
\begin{align}
    \mathbf{y}_i = \mathbf{H}_i \mathbf{x} + \mathbf{z}_i, \label{eq:received-signal}
\end{align}
where $\mathbf{H}_i = [\mathbf{h}_{i,1} \, \cdots \, \mathbf{h}_{i,K}]\in\mathbb{C}^{n_A\times K}$ denotes the channel matrix from the UEs to AP $i$ with $\mathbf{h}_{i,k}\in\mathbb{C}^{n_A}$ representing the channel vector from UE $k$. The vector $\mathbf{x} = [x_1 \, \cdots \, x_K]^T\in\mathbb{C}^{K}$ collects the transmitted signals from all UEs with covariance matrix $\mathbb{E}[\mathbf{x}\mathbf{x}^H] = \mathbf{P} = \text{diag}(\{p_k\}_{k\in\mathcal{K}})$. The term $\mathbf{z}_i\sim\mathcal{CN}(\mathbf{0}, \sigma_z^2\mathbf{I})$ denotes the additive noise vector.
The available bandwidth of the uplink wireless channel is denoted by $W$ Hz.

\section{Proposed Image-Splitting Multiple Access} \label{sec:hybrid}

In this section, we present the proposed ISMA framework for hybrid semantic-bit transmission. 

\subsection{Image Splitting and Superposition Coding} \label{sub:image-split-superposition}

To enable hybrid semantic-bit communication, UE $k$ divides its source image $\mathbf{u}_k$ into two disjoint subimages: a semantic part and bit-level part. These are denoted by $\mathbf{u}_{S,k}\in\mathbb{R}^{n_{S,k}}$ and $\mathbf{u}_{B,k}\in\mathbb{R}^{n_{B,k}}$, respectively, with dimensions $n_{S,k}$ and $n_{B,k}$.
The sizes of the two subimages are determined by splitting ratios such that $n_{S,k} = \alpha_{S,k}n_U$ and $n_{B,k} = \alpha_{B,k}n_U$, where $\alpha_{S,k}\geq 0$, $\alpha_{B,k}\geq 0$, and $\alpha_{S,k}+\alpha_{B,k} = 1$.

The semantic and bit subimages are encoded into transmitted symbols $x_{S,k}$ and $x_{B,k}$, respectively. These symbols are assigned transmit powers $\mathbb{E}[|x_{S,k}|^2] = p_{S,k}$ and $\mathbb{E}[|x_{B,k}|^2] = p_{B,k}$, satisfying $p_{S,k}\geq 0$, $p_{B,k}\geq 0$, and $p_{S,k}+p_{B,k}\leq P_{\text{tx}}$.
Each UE $k$ employs \textit{superposition coding} to transmit both symbols simultaneously, resulting in a composite transmit signal given by 
$x_k = x_{S,k} + x_{B,k}$.


\subsection{Fronthaul Compression and Decoding} \label{sub:fronthaul-compression}

Due to the limited fronthaul capacity between the APs and the CP, each AP $i$ forwards a quantized version of its received signal $\mathbf{y}_i$ to the CP.
Under a Gaussian test channel model \cite{Park:TSP13}, the quantized signal $\hat{\mathbf{y}}_i$ is given by
\begin{align}
    \hat{\mathbf{y}}_i = \mathbf{y}_i + \mathbf{q}_i, \label{eq:quantized-version}
\end{align}
where the quantization noise $\mathbf{q}_i\sim\mathcal{CN}(\mathbf{0}, \boldsymbol{\Omega}_i)$ is uncorrelated with $\mathbf{y}_i$, and $\boldsymbol{\Omega}_i\succeq\mathbf{0}$ denotes its covariance matrix. 
The required compression rate $R_{C,i}$ in bits per baseband sample is given as \cite{Gamal:Cambridge11}
\begin{align}
    R_{C,i} &= I\left( \mathbf{y}_i ; \hat{\mathbf{y}}_i\right) = g_i\left(\mathbf{p}, \boldsymbol{\Omega}_i\right) \label{eq:compression-rate} \\
    &=\log_2\det\left( \mathbf{H}_i\mathbf{P}\mathbf{H}_i^H + \sigma_z^2\mathbf{I} + \boldsymbol{\Omega}_i \right) - \log_2\det\left( \boldsymbol{\Omega}_i \right), \nonumber
\end{align}
with $\mathbf{p} = \{p_{S,k},p_{B,k}\}_{k\in\mathcal{K}}$.


By stacking all APs' quantized signals, the CP observes $\hat{\mathbf{y}} = [\hat{\mathbf{y}}_1^H \, \cdots \, \hat{\mathbf{y}}_{M}^H]^H \in \mathbb{C}^{n_A M}$ that can be expressed as
\begin{align}
    \hat{\mathbf{y}} = \sum\nolimits_{k\in\mathcal{K}} \mathbf{h}_k \left(x_{S,k} + x_{B,k}\right) + \mathbf{z} + \mathbf{q}, \label{eq:total-quantized-signal}
\end{align}
where we have defined $\mathbf{h}_k = [\mathbf{h}_{1,k}^H \, \cdots \, \mathbf{h}_{M,k}^H]^H \in \mathbb{C}^{n_A M}$, $\mathbf{z} = [\mathbf{z}_1^H \, \cdots \, \mathbf{z}_M]^H \sim \mathcal{CN}(\mathbf{0}, \sigma_z^2\mathbf{I})$, and $\mathbf{q} = [\mathbf{q}_1^H \, \cdots \, \mathbf{q}_M]^H \sim \mathcal{CN}(\mathbf{0}, \bar{\boldsymbol{\Omega}})$ with $\bar{\boldsymbol{\Omega}} = \text{blkdiag}(\{\boldsymbol{\Omega}_i\}_{i\in\mathcal{M}})$.

At the CP, decoding is performed via successive interference cancellation. The bit symbols $x_{B,k}$ are first decoded using linear combiners $\mathbf{c}_{B,k}\in\mathbb{C}^{n_A M}$, after which their contributions are removed from $\hat{\mathbf{y}}$. The semantic symbols $x_{S,k}$ are then decoded using combiners $\mathbf{c}_{S,k}\in\mathbb{C}^{n_A M}$.
The resulting signal-to-interference-plus-noise ratios (SINRs) for decoding $x_{B,k}$ and $x_{S,k}$, denoted by $\gamma_{B,k}(\mathbf{p},\boldsymbol{\Omega},\mathbf{c})$ and $\gamma_{S,k}(\mathbf{p},\boldsymbol{\Omega},\mathbf{c})$, respectively, are given as
\begin{align}
    \gamma_{X,k}(\mathbf{p},\boldsymbol{\Omega},\mathbf{c}) = \frac{ p_{X,k}|\mathbf{c}_{X,k}^H\mathbf{h}_k|^2 }{C_{\text{IF},k}^X}, \, X\in\{B,S\}, \label{eq:SINR}
\end{align}
where $\boldsymbol{\Omega} = \{\boldsymbol{\Omega}_i\}_{i\in\mathcal{M}}$, $\mathbf{c} = \{\mathbf{c}_{S,k}, \mathbf{c}_{B,k}\}_{k\in\mathcal{K}}$, $C_{\text{IF},k}^S = \sum_{l\in\mathcal{K}\setminus\{k\}} p_{S,l}|\mathbf{c}_{S,k}^H \mathbf{h}_l|^2 + \sigma_z^2\|\mathbf{c}_{S,k}\|^2 + \mathbf{c}_{S,k}^H \bar{\boldsymbol{\Omega}} \mathbf{c}_{S,k}$ and $C_{\text{IF},k}^B=p_{S,k}|\mathbf{c}_{B,k}^H \mathbf{h}_k|^2 + \sum_{l\in\mathcal{K}\setminus\{k\}} \left(p_{B,l} + p_{S,l}\right)|\mathbf{c}_{B,k}^H \mathbf{h}_l|^2 + \sigma_z^2\|\mathbf{c}_{B,k}\|^2 + \mathbf{c}_{B,k}^H \bar{\boldsymbol{\Omega}} \mathbf{c}_{B,k}$.
The optimal combiners that maximize these SINRs are given by standard MMSE receivers.

\subsection{Delivery Time} \label{sub:delivery-time}

The delivery time $\tau_T$ for transmitting the UEs' images to the CP is given by $\tau_T = \tau_W + \tau_F$,
where $\tau_W$ and $\tau_F$ denote the wireless and fronthaul delays, respectively.


\subsubsection{Wireless Delivery Time $\tau_W$}

The wireless transmission completes when the baseband samples necessary to decode all data symbols $\{x_{S,k}, x_{B,k}\}_{k\in\mathcal{K}}$ are received by the APs. 
Hence, the delivery time on the wireless link is given by
\begin{align}
    \tau_W = \max_{k\in\mathcal{K}} \big\{ \tau_{W,S,k}, \tau_{W,B,k} \big\}, \label{eq:time-wireless}
\end{align}
where $\tau_{W,S,k}$ and $\tau_{W,B,k}$ denote the time required to transmit $x_{S,k}$ and $x_{B,k}$, respectively.

For the bit-encoded symbol $x_{B,k}$, the delivery time $\tau_{W,B,k}$ is given by
\begin{align}
    \tau_{W,B,k} = \frac{8 \alpha_{B,k} D_B}{R_{B,k}}, \label{eq:time-wireless-bit}
\end{align}
where the factor 8 converts bytes to bits, and the achievable rate $R_{B,k}$ in bps is bounded as
\begin{align}
    R_{B,k} \leq W \log_2\left( 1 + \gamma_{B,k}(\mathbf{p},\boldsymbol{\Omega},\mathbf{c}) \right). \label{eq:rate-bit}
\end{align}

For the semantic symbol $x_{S,k}$, following \cite[Sec. IV-A]{Li:TWC25}, the delivery time $\tau_{W,S,k}$ is proportional to the number of semantic symbols $\alpha_{S,k}D_S$ transmitted, expressed as
\begin{align}
    \tau_{W,S,k} = \frac{\alpha_{S,k}D_S}{W}. \label{eq:time-wireless-semantic}
\end{align}

\subsubsection{Fronhtaul Delivery Time $\tau_F$}

During the wireless transmission period, each AP $i$ observes $W \tau_W$ baseband samples of $\mathbf{y}_i$. The time required for AP $i$ to forward the corresponding quantized samples $\hat{\mathbf{y}}_i$ to the CP is given by
\begin{align}
    \tau_{F,i} = \frac{R_{C,i} W\tau_W}{C_F}, \label{eq:time-fronthaul-AP-i}
\end{align}
where the compression rate $R_{C,i}$ is defined in (\ref{eq:compression-rate}).
Since the CP can start decoding only after receiving the quantized signals from all APs, the overall fronthaul delivery time $\tau_F$ is given as
\begin{align}
    \tau_F = \max_{i\in\mathcal{M}} \, \tau_{F,i}. \label{eq:time-fronthaul}
\end{align}

\subsection{Peak MSE (PMSE)} \label{sub:peak-MSE}

The quality of the reconstructed image at the CP is evaluated using the \textit{peak mean squared error (PMSE)} metric \cite{Li:TWC25}.
Denoting the image reconstructed by the CP for $\mathbf{u}_k$ as $\hat{\mathbf{u}}_k$, the PMSE between $\hat{\mathbf{u}}_k$ and $\mathbf{u}_k$ is defined as
\begin{align}
    \epsilon_k = \frac{ (1/n_U) \|\mathbf{u}_k - \hat{\mathbf{u}}_k\|^2 }{u_{\max}^2}. \label{eq:PMSE-definition}
\end{align}
Since a fraction $\alpha_{S,k}$ of the image is transmitted in semantic mode and the remaining fraction $\alpha_{B,k}$ in bit mode, we express $\epsilon_k$ as
\begin{align}
    \epsilon_k = \alpha_{S,k} \epsilon_{S,k} + \alpha_{B,k} \epsilon_{B,k}, \label{eq:PMSE-fractional}
\end{align}
where $\epsilon_{S,k}$ and $\epsilon_{B,k}$ denote the PMSEs of the semantic and bit subimages, respectively.

As shown in \cite{Zhang:JSAC25,Li:TWC25}, the PMSE under semantic mode decreases with the received SINR $\gamma_{S,k}(\mathbf{p},\boldsymbol{\Omega},\mathbf{c})$ and can be well approximated by a generalized logistic function:
\begin{align}
    \epsilon_{S,k} \approx \tilde{\epsilon}_{S,k}\left(\boldsymbol{p},\boldsymbol{\Omega},\boldsymbol{c}\right)=A+\frac{D}{ B+\left(\gamma_{S,k}\left(\boldsymbol{p},\boldsymbol{\Omega},\boldsymbol{c}\right)\right)^E }, \label{eq:PMSE-approximation}
\end{align}
where the constants $A,B\in\mathbb{R}$, $D > 0$, and $E \geq 1$ are obtained through curve fitting.

For the bit-encoded transmission, if the rate constraint (\ref{eq:rate-bit}) is met, reliable decoding can be achieved with negligible error using capacity-achieving channel codes. Hence, we have $\epsilon_{B,k} = 0$ \cite{Li:TWC25}, simplifying the overall PMSE to $\epsilon_k = \alpha_{S,k} \epsilon_{S,k}$.

\section{Optimization} \label{sec:optimization}

In this section, we address the optimization of the ISMA framework described in Sec. \ref{sec:hybrid}.
We formulate the optimization problem, followed by the development of an efficient iterative algorithm. We then analyze the computational complexity of the proposed algorithm.

\subsection{Problem Formulation} \label{sub:problem-formulation}

We jointly optimize the split variables $\boldsymbol{\alpha} = \{\alpha_{S,k}, \alpha_{B,k}\}_{k\in\mathcal{K}}$, the power control variables $\mathbf{p}$, the quantization noise covariance matrices $\boldsymbol{\Omega}$, and the combining vectors $\mathbf{c}$ to minimize a weighted sum of the total delivery time $\tau_T=\tau_W+\tau_F$ and the sum-PMSE $\sum_{k\in\mathcal{K}}\epsilon_k \approx \sum_{k\in\mathcal{K}}  \alpha_{S,k}\tilde{\epsilon}_{S,k}(\mathbf{p},\boldsymbol{\Omega},\mathbf{c})$. The problem is formulated as
\begingroup
\allowdisplaybreaks
\begin{subequations} \label{eq:problem-original}
\begin{align}
    \!\!\!\!\underset{ ^{\boldsymbol{\alpha}, \mathbf{p}, \boldsymbol{\Omega},}_{ \mathbf{c}, \boldsymbol{\tau}, \boldsymbol{R} } } {\mathrm{min.}}\,\,\, & \rho\left(\tau_W + \tau_F\right)+\left(1-\rho\right)\sum_{k\in\mathcal{K}}\alpha_{S,k}\tilde{\epsilon}_{S,k}\left(\boldsymbol{p},\boldsymbol{\Omega},\boldsymbol{c}\right) \label{eq:problem-original-objective} \\
 \mathrm{s.t. }\quad & \tau_W \geq \frac{8\alpha_{B,k} D_B}{R_{B,k}}, \, \forall k\in\mathcal{K}, \label{eq:problem-original-time-wireless-bit} \\
 & R_{B,k} \!\leq \! W \! \log_2(1 \!+\! \gamma_{B,k}(\mathbf{p},\boldsymbol{\Omega},\mathbf{c})), \forall k\in\mathcal{K}, \label{eq:problem-original-rate-wireless-bit}\\
 & \tau_W \geq \frac{\alpha_{S,k} D_S}{W}, \, \forall k\in\mathcal{K}, \label{eq:problem-original-time-wireless-semantic} \\
 & \tau_F \geq \frac{R_{C,i} W \tau_W}{C_F}, \, \forall i\in\mathcal{M}, \label{eq:problem-original-time-fronthaul} \\
 & R_{C,i} \geq g_i\left( \mathbf{p}, \boldsymbol{\Omega}_i \right) \, \forall i\in\mathcal{M}, \label{eq:problem-original-rate-fronthaul} \\
 & \alpha_{S,k}, \alpha_{B,k}\geq 0, \alpha_{S,k}+\alpha_{B,k}=1, \forall k\in\mathcal{K}, \label{eq:problem-original-split-variable} \\
 & p_{S,k},p_{B,k}\geq 0, p_{S,k}+p_{B,k} \leq P_{\text{tx}}, \forall k\in\mathcal{K}, \label{eq:problem-original-power} \\
 & \boldsymbol{\Omega}_i \succeq \mathbf{0}, \, \forall i\in\mathcal{M}, \label{eq:problem-original-Omega-psd}
\end{align}
\end{subequations}
\endgroup
where $\boldsymbol{\tau} = \{\tau_W, \tau_F\}$ and $\boldsymbol{R} = \{R_{B,k}\}_{k\in\mathcal{K}}\cup\{R_{C,i}\}_{i\in\mathcal{M}}$. In (\ref{eq:problem-original-objective}), $\rho\in[0,1]$\footnote{As $\rho$ increases, the optimized delivery time monotonically decreases while the optimized PMSE monotonically increases. Hence, for a given latency or reconstruction requirement, the corresponding value of $\rho$ can be efficiently obtained via a bisection search.} is a weight factor controlling the tradeoff between delivery time and reconstruction quality (i.e., PMSE).

\subsection{Optimization Algorithm} \label{sub:optimization-algorithm}

Problem (\ref{eq:problem-original}) is non-convex due to the objective function (\ref{eq:problem-original-objective}) and the constraints (\ref{eq:problem-original-time-wireless-bit})-(\ref{eq:problem-original-rate-fronthaul}). To address this, we develop an iterative algorithm based on successive convex approximation and fractional programming techniques.

\subsubsection{Handling Objective Function}

The non-convexity of (\ref{eq:problem-original-objective}) stems from the PMSE terms $\tilde{\epsilon}_{S,k}(\mathbf{p},\boldsymbol{\Omega}, \mathbf{c})$. To address this, we construct a surrogate function that satisfies
\begin{align}    \tilde{\epsilon}_{S,k}\left(\gamma_{S,k}\left(\boldsymbol{p},\boldsymbol{\Omega},\boldsymbol{c}\right)\right) &\leq \zeta_k\left( \gamma_{S,k}\left(\boldsymbol{p},\boldsymbol{\Omega},\boldsymbol{c}\right), \gamma_{S,k}^{\circ}\right) \nonumber\\
    &\hspace{-1.85cm} = A+\frac{D}{B+J\left(  \gamma_{S,k}\left(\boldsymbol{p},\boldsymbol{\Omega},\boldsymbol{c}\right), \gamma_{S,k}^{\circ},E\right)}, \label{eq:upper-bound-PMSE}
\end{align}
where $J(\gamma, \gamma^{\circ}, E)$ is obtained via first-order Taylor expansion of the convex function $\gamma^E$ with $E \geq 1$ and $\gamma\geq 0$ at a reference point $\gamma = \gamma^{\circ}$, i.e.,
$J(\gamma, \gamma^{\circ}, E) = (\gamma^{\circ})^E + E (\gamma^{\circ})^{E-1} \left( \gamma - \gamma^{\circ} \right) \leq \gamma^E$.
The equality in (\ref{eq:upper-bound-PMSE}) holds when 
\begin{align}
\gamma_{S,k}^{\circ} = \gamma_{S,k}\left(\boldsymbol{p},\boldsymbol{\Omega},\boldsymbol{c}\right). \label{eq:optimal-gamma-circle}
\end{align}

Since the objective function in (\ref{eq:problem-original-objective}) still remains non-convex despite using the surrogate functions in (\ref{eq:upper-bound-PMSE}), we introduce a dummy variable $\hat{\gamma}_{S,k}$, which allows the PMSE term $\zeta_k( \hat{\gamma}_{S,k}, \gamma_{S,k}^{\circ})$ to become convex by replacing $\gamma_{S,k}(\boldsymbol{p},\boldsymbol{\Omega},\boldsymbol{c})$, while being subject to the non-convex constraint:
\begin{align}
    \hat{\gamma}_{S,k} \leq \gamma_{S,k}\left(\boldsymbol{p},\boldsymbol{\Omega},\boldsymbol{c}\right). \label{eq:epigraph-SINR}
\end{align}
To manage the non-convexity of (\ref{eq:epigraph-SINR}), we apply the quadratic transform \cite[Prop.~1]{Shen:ATN19}, resulting in a stricter constraint:
\begin{align}
    \hat{\gamma}_{S,k} \leq \tilde{\gamma}_{S,k}\left(\boldsymbol{p},\boldsymbol{\Omega},\boldsymbol{c},\lambda_{S,k}\right), \label{eq:convexified-SINR-constraint}
\end{align}
where the function $\tilde{\gamma}_{S,k}\left(\boldsymbol{p},\boldsymbol{\Omega},\boldsymbol{c},\lambda_{S,k}\right)$ is defined as
\begin{align}    \tilde{\gamma}_{S,k}\left(\boldsymbol{p},\boldsymbol{\Omega},\boldsymbol{c},\lambda_{S,k}\right) = &2\operatorname{Re}\{\sqrt{p_{S,k}}\mathbf{h}_k^H\mathbf{c}_{S,k}\lambda_{S,k}\} \nonumber\\&-|\lambda_{S,k}|^2 C_{\text{IF},k}^S, \label{eq:SINR-semantic-convexify}
\end{align}
with $\lambda_{S,k} \in \mathbb{C}$.
The constraints (\ref{eq:epigraph-SINR}) and (\ref{eq:convexified-SINR-constraint}) become equivalent when $\lambda_{S,k}$ is chosen as
\begin{align}
    \lambda_{S,k}=(\sqrt{p_{S,k}}\mathbf{c}_{S,k}^H\mathbf{h}_k)/C_{\text{IF},k}^S. \label{eq:SINR-semantic-auxiliary}
\end{align}

\subsubsection{Handling Non-Convex Constraints}


We next address the non-convex constraints (\ref{eq:problem-original-time-wireless-bit})-(\ref{eq:problem-original-rate-fronthaul}). 
To this end, we adopt the quadratic transform \cite[Prop.~1]{Shen:ATN19} in conjunction with the matrix Lagrangian dual transform \cite[Thm. 2]{Shen:ATN19} and restate the time and wireless rate constraints (\ref{eq:problem-original-time-wireless-bit})-(\ref{eq:problem-original-time-fronthaul}) as
\begin{subequations} \label{eq:convexified-constraints}
\begin{align}
    &2\theta_{B,k}^W\sqrt{\tau_W}-(\theta_{B,k}^W)^2\alpha_{B,k}\geq\frac{8D_B}{R_{B,k}}, k\in\mathcal{K}, \label{eq:convexified-constraints-time-wireless-bit}\\
        &2\theta_{S,k}^W\sqrt{\tau_W}-(\theta_{S,k}^W)^2\alpha_{S,k}\geq\frac{D_S}{W}, k\in\mathcal{K},\label{eq:convexified-constraints-time-wireless-semantic} \\
        &2\theta^F\sqrt{\tau_F}-(\theta^F)^2\tau_W\geq\frac{WR_{C,i}}{C_F}, i\in\mathcal{M}, \label{eq:convexified-constraints-time-fronthaul} \\
        & \frac{1}{W}R_{B,k} \;\geq \log_2\left(1+v_{B,k}\right)-\frac{v_{B,k}}{\ln2} \nonumber\\
    &\qquad+ \frac{1+v_{B,k}}{\ln2}\bigl(2\operatorname{Re}\{\sqrt{p_{B,k}}\mathbf{h}_k^H\mathbf{c}_{B,k}\lambda_{B,k}\} \nonumber\\ 
    &\qquad-|\lambda_{B,k}|^2\left( p_{B,k}|\mathbf{c}_{B,k}^H\mathbf{h}_k|^2 + C_{\text{IF},k}^B\right)\bigr), k\in\mathcal{K}, \label{eq:convexified-constraints-rate-wireless}
\end{align}
\end{subequations}
where $\theta_{B,k}^W\geq 0$, $\theta_{S,k}^W\geq 0$, $\theta^F\geq 0$, $v_{B,k}\geq 0$, and $\lambda_{B,k}\in\mathbb{C}$ are auxiliary variables. 
The constraints in (\ref{eq:convexified-constraints}) are more conservative than (\ref{eq:problem-original-time-wireless-bit})-(\ref{eq:problem-original-time-fronthaul}).

The fronthaul rate constraint (\ref{eq:problem-original-rate-fronthaul}) is handled via Fenchel's inequality \cite[Lem.~1]{Zhou:TSP16}, leading to the stricter condition:
\begin{align}
    &R_{C,i} \geq \log_2\det(\mathbf{\Sigma}_i)+\frac{1}{\ln2}\text{tr}\left(\mathbf{\Sigma}_i^{-1}\left(\mathbf{H}_i \mathbf{P}\mathbf{H}_i^H+\sigma^2\mathbf{I}+\mathbf{\Omega}_i\right)\right) \nonumber\\
        &\hspace{1.85cm}-\frac{n_A}{\ln2}-\log_2\det(\mathbf{\Omega}_i), i\in\mathcal{M}, \label{eq:convexified-constraint-Fenchel}
\end{align}
for $\boldsymbol{\Sigma}_i \succ \mathbf{0}$.

It is noteworthy that, for fixed auxiliary variables, the constraints (\ref{eq:convexified-constraints}) and (\ref{eq:convexified-constraint-Fenchel}) become convex.
Furthermore, the restated constraints become equivalent to the original constraints (\ref{eq:problem-original-time-wireless-bit})-(\ref{eq:problem-original-rate-fronthaul}) when the auxiliary variables are chosen as 
\begin{subequations} \label{eq:optimal-auxiliary}
\begin{align}
    &\theta_{B,k}^W=\frac{\sqrt{\tau_W}}{\alpha_{B,k}}, \,\,\theta_{S,k}^W=\frac{\sqrt{\tau_W}}{\alpha_{S,k}}, \,\,\theta^F=\frac{\sqrt{\tau_F}}{\tau_W},\label{eq:optimal-auxiliary-time-bit-semantic-fronthaul} \\   &\boldsymbol{\Sigma}_i=\mathbf{H}_i\mathbf{P}\mathbf{H}_i^H + \sigma^2\mathbf{I} + \mathbf{\Omega}_i, \label{eq:optimal-auxiliary-fronthaul-rate} \\    &v_{B,k}=\frac{p_{B,k}|\mathbf{c}_{B,k}^H\mathbf{h}_k|^2}{C_{\text{IF},k}^B}, \label{eq:optimal-auxiliary-rate-v}\\  &\lambda_{B,k}=\sqrt{p_{B,k}}\left(p_{B,k}|\mathbf{c}_{B,k}^H\mathbf{h}_k|^2+C_{\text{IF},k}^B\right)^{-1}\mathbf{c}_{B,k}^H\mathbf{h}_k.\label{eq:optimal-auxiliary-rate-lambda}
\end{align}
\end{subequations}

\subsubsection{Proposed Algorithm}

Based on the above transformations, problem (\ref{eq:problem-original}) can be reformulated as
\begingroup
\allowdisplaybreaks
\begin{subequations} \label{eq:problem-Proposed}
\begin{align}
    \!\!\!\!\underset{ ^{\boldsymbol{\alpha}, \mathbf{p}, \boldsymbol{\Omega},\mathbf{c}, \boldsymbol{\tau},\boldsymbol{R},}_{ \hat{\boldsymbol{\gamma}}, \boldsymbol{\gamma}^{\circ},\boldsymbol{\lambda}, \boldsymbol{\theta}, \mathbf{v}, \boldsymbol{\Sigma} } } {\mathrm{min.}}\,\,\, & \!\!\rho\left(\tau_W + \tau_F\right) \!+\!\left(1\!-\!\rho\right)\!\sum_{k\in\mathcal{K}} \! \alpha_{S,k}\zeta_k\left(\hat{\gamma}_{S,k}, \gamma_{S,k}^{\circ}\right) \label{eq:problem-Proposed-objective} \\
 \mathrm{s.t. }\quad & (\ref{eq:convexified-constraints}), (\ref{eq:convexified-constraint-Fenchel}), \label{eq:problem-Proposed-time-fronthaul-rate-wireless-bit}\\
 & \hat{\gamma}_{S,k} \leq \tilde{\gamma}_{S,k}\left(\boldsymbol{p},\boldsymbol{\Omega},\boldsymbol{c},\lambda_{S,k}\right), \forall k\in\mathcal{K}, \label{eq:problem-Proposed-SINR-sem}\\
 & \alpha_{S,k}, \alpha_{B,k}\geq 0, \alpha_{S,k}+\alpha_{B,k}=1, \forall k\in\mathcal{K}, \label{eq:problem-Proposed-split-variable} \\
 & p_{S,k},p_{B,k}\geq 0, p_{S,k}+p_{B,k} \leq P_{\text{tx}}, \forall k\in\mathcal{K}, \label{eq:problem-Proposed-power} \\
 & \boldsymbol{\Omega}_i \succeq \mathbf{0}, \, \forall i\in\mathcal{M}, \label{eq:problem-Proposed-Omega-psd}
\end{align}
\end{subequations}
\endgroup
where $\hat{\boldsymbol{\gamma}}=\{\hat{\gamma}_{S,k}\}_{k\in \mathcal{K}}$, $\boldsymbol{\gamma}^{\circ} = \{\gamma_{S,k}^{\circ}\}_{k\in\mathcal{K}}$, $\boldsymbol{\lambda} = \{\lambda_{S,k}, \lambda_{B,k}\}_{k\in\mathcal{K}}$, $\boldsymbol{\theta} = \{\theta_{B,k}^W,\theta_{S,k}^W\}_{k\in\mathcal{K}}\cup\{\theta^F\}$, $\mathbf{v} = \{v_{B,k}\}_{k\in\mathcal{K}}$, and $\boldsymbol{\Sigma} = \{\boldsymbol{\Sigma}_i\}_{i\in\mathcal{M}}$.

Although (\ref{eq:problem-Proposed}) is still non-convex, it exhibits a block-wise convex structure. Specifically, for fixed auxiliary variables, the problem becomes convex with respect to each block of $\boldsymbol{\alpha}$ and $\{\mathbf{p}, \boldsymbol{\Omega}\}$, along with $\{\bold{\tau}, \mathbf{R}, \hat{\boldsymbol{\gamma}}\}$.
Additionally, the optimal $\{ \mathbf{c}, \boldsymbol{\gamma}^{\circ},\boldsymbol{\lambda}, \boldsymbol{\theta}, \mathbf{v}, \boldsymbol{\Sigma}\}$ for fixed others are given in closed form as (\ref{eq:optimal-gamma-circle}), (\ref{eq:SINR-semantic-auxiliary}), and (\ref{eq:optimal-auxiliary}).
This structure motivates the use of an alternating optimization (AO) framework, as detailed in Algorithm 1.
Since each step either admits a globally optimal solution or a closed-form update, the objective value in (\ref{eq:problem-Proposed-objective}) is non-increasing over iterations.
Therefore, the proposed AO algorithm converges to a stationary point of (\ref{eq:problem-Proposed}).


\begin{algorithm}
\caption{Proposed Alternating Optimization Algorithm}

\textbf{\footnotesize{}1}~\textbf{initialize:}

\textbf{\footnotesize{}2}~Set $\{\boldsymbol{\alpha},\mathbf{p},\boldsymbol{\Omega},\boldsymbol{c}\}$ to an arbitrary point that satisfies (\ref{eq:problem-Proposed-split-variable})-(\ref{eq:problem-Proposed-Omega-psd}), and calculate the objective value $f_{\text{obj}}^{\text{old}}$ with the initialized $\{\boldsymbol{\alpha},\mathbf{p},\boldsymbol{\Omega},\boldsymbol{c}\}$, and the outer iteration count $n^{\text{out}} \xleftarrow{} 1$

\textbf{\footnotesize{}3}~\textbf{repeat}

\textbf{\footnotesize{}4}~~~~\textbf{repeat}

\textbf{\footnotesize{}5}~~~~~~~~~~Update $\{ \boldsymbol{\gamma}^{\circ}, \boldsymbol{\lambda},\boldsymbol{\theta},\mathbf{v}, \boldsymbol{\Sigma}\}$ according to (\ref{eq:optimal-gamma-circle}), (\ref{eq:SINR-semantic-auxiliary}), and

~~~~~~~~~~(\ref{eq:optimal-auxiliary}).

\textbf{\footnotesize{}6}~~~~~~~~~Update $\{\mathbf{p},\mathbf{\Omega}\}$ as a solution of the convex problem

~~~~~~~~~~obtained by fixing $\{ \boldsymbol{\alpha},\mathbf{c}, \boldsymbol{\gamma}^{\circ}, \boldsymbol{\lambda},\boldsymbol{\theta},\mathbf{v}, \boldsymbol{\Sigma}\}$ in (\ref{eq:problem-Proposed}).  

\textbf{\footnotesize{}7}~~~~~~~~~Update $\mathbf{c}$ as standard MMSE receivers.

\textbf{\footnotesize{}8}~~~~\textbf{until} Converged or $n^{\text{power}} \geq n_{\text{max
}}^{\text{power}}$

~~~~~~~~(Otherwise, set $n^{\text{power}} \xleftarrow{} n^{\text{power}} +1$)

\textbf{\footnotesize{}9}~~~~\textbf{repeat}

\textbf{\footnotesize{}10}~~~~~~~~Update $ \boldsymbol{\theta}$ according to (\ref{eq:optimal-auxiliary-time-bit-semantic-fronthaul}).

\textbf{\footnotesize{}11}~~~~~~~~Update $\boldsymbol{\alpha}$ as a solution of the convex problem

~~~~~~~~~~~obtained by fixing $\{ \mathbf{p}, \boldsymbol{\Omega},\mathbf{c}, \boldsymbol{\gamma}^{\circ}, \boldsymbol{\lambda},\boldsymbol{\theta},\mathbf{v}, \boldsymbol{\Sigma}\}$ in (\ref{eq:problem-Proposed}).  

\textbf{\footnotesize{}12}~~~\textbf{until} Converged or $n^{\text{alpha}} \geq n_{\text{max
}}^{\text{alpha}}$

~~~~~~~~(Otherwise, set $n^{\text{alpha}} \xleftarrow{} n^{\text{alpha}} +1$)

\textbf{\footnotesize{}13}~\textbf{until} Converged or $n^{\text{out}} \geq n_{\text{max
}}^{\text{out}}$

~~~~~(Otherwise, set $n^{\text{out}} \xleftarrow{} n^{\text{out}} +1$)

\end{algorithm}

\subsubsection{Complexity Analysis} \label{sub:complexity}

The computational complexity of Algorithm 1 is given by the product of the number of iterations and the per-iteration complexity.
The dominant computational cost per iteration  arises from solving the convex problems for updating $\{ \mathbf{p},\mathbf{\Omega},\mathbf{c}\}$ and $\boldsymbol{\alpha}$.
Specifically, the worst-case complexities of the convex problems solved in Steps 6 and 11 are $\mathcal{O}(KM^3n_A^6+M^4n_A^8)$ and $\mathcal{O}(K^4+KM)$, respectively \cite{BTal:LN19}. Therefore, the overall per-iteration complexity, in the worst case, is polynomial in the network size parameters $M$, $n_A$, and $K$.
Regarding the number of iterations, we numerically observed that the proposed algorithm converges within a few iterations.




\section{Numerical Results} \label{sec:numerical}

In this section, we present numerical results that confirm the effectiveness of the proposed ISMA framework in balancing the tradeoff between delivery time and reconstruction quality.
We consider a circular service area with a radius 100 m, where $M=4$ APs, each with $n_A=2$ antennas, and $K\in\{4, 8\}$ UEs are uniformly distributed, while maintaining a minimum separation of 10 m.
The carrier frequency and system bandwidth are set to $f_c=3.5$ GHz and $5$ MHz, respectively.
We adopt a spatially white Rayleigh fading model such that $\mathbf{h}_{i,k}\sim \mathcal{CN}(\mathbf{0},\beta_{i,k}\mathbf{I})$, where $\beta_{i,k}=20\log_{10}(4\pi f_c/c)+31\log d_{i,k}$ denotes the pathloss with $c$ and $d_{i,k}$ representing the speed of light and the propagation distance, respectively.
The maximum transmit power is set to $P_{\text{tx}}=0.1$ W, and the noise spectral density is -174 dBm/Hz.
Following \cite{Li:TWC25}, we set $\delta = 1/6$ and $D_B = 60$ kB.
We consider the following baseline schemes: \textit{i)} \textit{BitOnly}: All UEs employ the BitCom mode exclusively, i.e., $(\alpha_{B,k}, \alpha_{S,k})=(1,0), \forall k$; \textit{ii)} \textit{SemOnly}: All UEs employ the SemCom mode exclusively, i.e., $(\alpha_{B,k}, \alpha_{S,k})=(0,1), \forall k$; \textit{iii)} \textit{Random Split}: Each UE randomly selects its splitting ratios $\boldsymbol{\alpha}$; \textit{iv)} \textit{Equal Split}: Each UE equally divides its image between the two modes, i.e., $(\alpha_{B,k}, \alpha_{S,k})=(0.5,0.5), \forall k$.
For all these schemes, the remaining optimization variables for fixed $\boldsymbol{\alpha}$ are obtained using Algorithm 1 with minor modifications.

\begin{figure*}
\centering
\subfloat[\small Average compound cost ($K\in\{4,8\}$)]{\includegraphics[width=0.3\linewidth, height=0.3\linewidth]{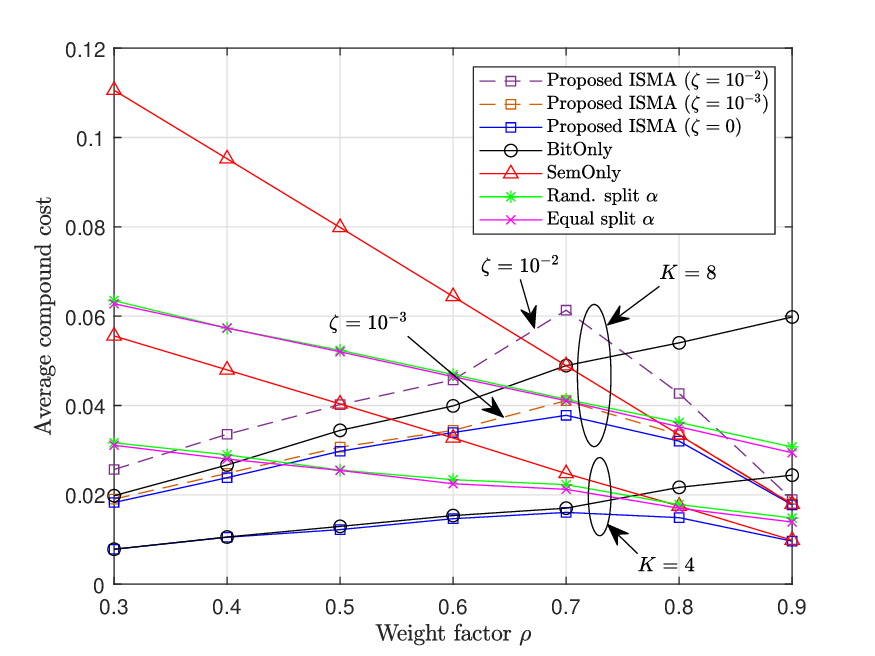}}\label{fig:cost}\hfil
\subfloat[\small Average delivery time ($K=8$)]{\includegraphics[width=0.3\linewidth, height=0.3\linewidth]{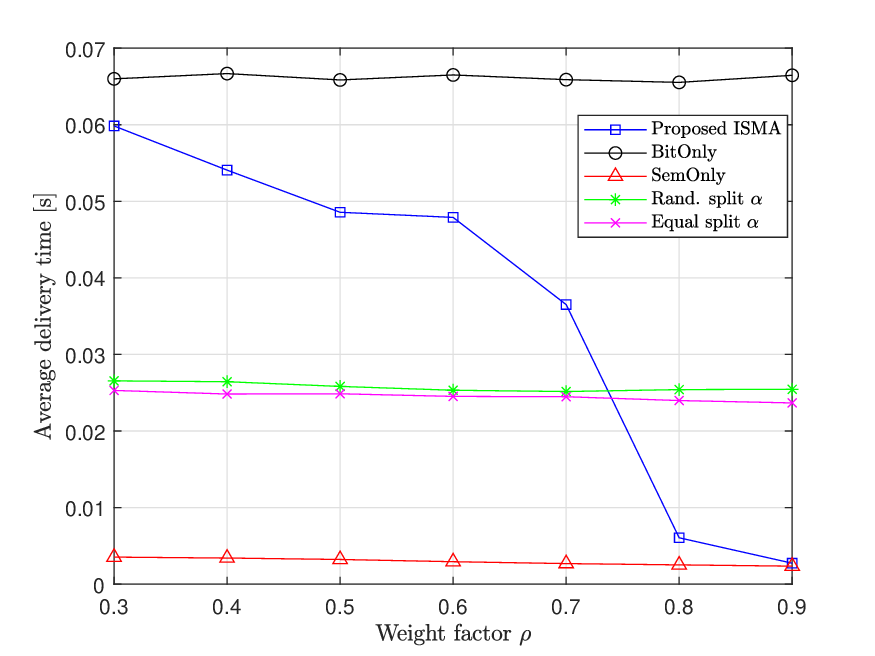}}\label{fig:time}\hfil
\subfloat[\small Average sum-PMSE ($K=8$)]{\includegraphics[width=0.3\linewidth, height=0.3\linewidth]{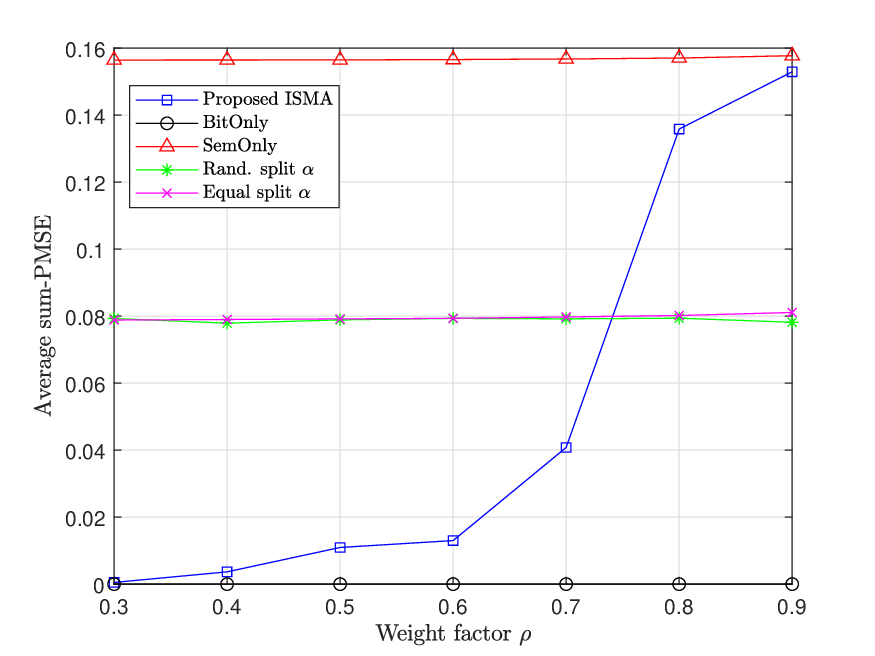}}\label{fig:PMSE}\hfil
\caption{\small Performance comparisons between the proposed and baseline schemes with respect to the weight factor $\rho$}
\label{fig:Performance}
\end{figure*}

Fig. \ref{fig:Performance} compares the proposed and baseline schemes in terms of the average compound cost defined in (\ref{eq:problem-original-objective}), as well as the delivery time and sum-PMSE, while varying the weight factor $\rho$. Fig. \ref{fig:Performance}(a) shows that the proposed ISMA scheme consistently achieves the lowest compound cost among all considered schemes, with the most significant gains observed in the  moderate regime of $\rho$.
This result demonstrates that the adaptive splitting strategy of ISMA effectively balances the tradeoff between delivery time and semantic reconstruction distortion.
The performance gain becomes more pronounced as the number of UEs increases, as both delivery latency and reconstruction quality degrade due to interference coupling and increased fronthaul load.
Comparing BitOnly and SemOnly, the SemCom mode is more preferable when delivery delay is prioritized, corresponding to smaller $\rho$, whereas the BitCom mode becomes more favorable when reconstruction quality is emphasized.
This interpretation is further supported by Figs. \ref{fig:Performance}(b) and \ref{fig:Performance}(c), where the SemOnly scheme achieves substantially lower delivery time than the BitOnly scheme at the expense of significantly higher semantic distortion.
Furthermore, Fig. \ref{fig:Performance}(a) evaluates the proposed ISMA under different CSI error levels, where ISMA is designed based on the nominal CSI $\hat{\mathbf{h}}_{i,k}\sim\mathcal{CN}(\mathbf{0},\beta_{i,k}(1-\zeta)\mathbf{I})$ with a relative CSI error level $\zeta\in[0,1]$. The figure shows a gradual performance degradation as $\zeta$ increases, motivating further investigation into robust designs.



\section{Conclusion} \label{sec:conclusion}

We have proposed an ISMA framework for hybrid semantic-bit transmission in cell-free MIMO networks. Inspired by the RSMA principle, each UE adaptively divides its source image into bit and semantic parts and employs superposition coding to simultaneously transmit both SemCom and BitCom signals.
We have developed an AO algorithm that iteratively optimizes the splitting ratios, power control, fronthaul quantization noise covariance, and linear combining variables, with the goal of minimizing a weighted sum of total delivery time and sum-PMSE for image reconstruction.
Numerical results verified that the proposed ISMA scheme outperforms conventional benchmark schemes, including BitOnly and SemOnly methods. These results demonstrate the potential of ISMA as an effective solution for low-latency image transmission in mobile edge computing \cite{Peng:TGCN22} and digital twin systems \cite{Chen:TMC26}.

\end{document}